\documentclass[aps,prl,reprint,preprintnumbers,floatfix,superscriptaddress,nofootinbib,amsmath,amssymb]{revtex4-2}
\usepackage[T1]{fontenc}
\usepackage{graphicx}
\usepackage{tikz}
\usepackage{microtype}
\usepackage[hidelinks]{hyperref}

\begin{document}

\preprint{USTC-ICTS/PCFT-26-112}

\title{All two-loop six-point massless integrals}

\author{Yuanche Liu}
\email{liuyuanche@mail.ustc.edu.cn}
\affiliation{Interdisciplinary Center for Theoretical Study, University of Science and Technology of China, Hefei, Anhui 230026, China}

\author{Antonela Matija\v{s}i\'{c}}
\email{amatijas@uni-mainz.de}
\affiliation{PRISMA Cluster of Excellence, Institut f\"{u}r Physik, Johannes Gutenberg-Universit\"{a}t Mainz, Staudinger Weg 7, 55099 Mainz, Germany}

\author{Zihua Yang}
\email{yangzihua@mail.ustc.edu.cn}
\affiliation{School of Physical Sciences, University of Science and Technology of China, Hefei, Anhui 230026, China}

\author{Yu Wu}
\email{wy626@mail.ustc.edu.cn}
\affiliation{Laboratoire d'Annecy de Physique Th\'eorique,
CNRS et Universit\'e Savoie Mont Blanc,
9 Chemin de Bellevue, F-74941 Annecy, France}

\author{Yang Zhang}
\email{yzhphy@ustc.edu.cn}
\affiliation{Interdisciplinary Center for Theoretical Study, University of Science and Technology of China, Hefei, Anhui 230026, China}
\affiliation{Peng Huanwu Center for Fundamental Theory, Hefei, Anhui 230026, China}
\affiliation{Center for High Energy Physics, Peking University, Beijing 100871, China}

\begin{abstract}
We compute all nonplanar two-loop six-point massless Feynman integrals, completing the set of master integrals required for full-color two-loop six-parton scattering amplitudes. Using the agent-assisted framework \textsc{CANON}, we construct pure integral bases and determine the corresponding alphabet and symbols. Together with the planar families, we obtain a complete basis of hexagon functions with just $57$ seed orbits at weight four. We demonstrate numerical evaluation in the physical $2\to4$ scattering region using \textsc{CHESS}. Our results provide essential building blocks for full-color NNLO QCD predictions for four-jet production at hadron colliders.

\end{abstract}

\maketitle

\section{Introduction}

Multijet production at the Large Hadron Collider probes perturbative QCD over a wide range of scales and constitutes a major background to searches for new physics.
Multijet measurements also allow a precise determination of the strong coupling $\alpha_s$~\cite{ATLAS:2023MultijetAlphaS}.
Matching this experimental precision for three- and four-jet production requires two-loop QCD corrections involving five- and six-point integrals, respectively.
Massless two-loop five-point master integrals~\cite{Papadopoulos:2015jft,Gehrmann:2018yef,Abreu:2018rcw,Chicherin:2018mue,Chicherin:2018old} were a key ingredient in predictions for three-jet production at next-to-next-to-leading order (NNLO)~\cite{Czakon:2021mjy}.
They enter leading-color~\cite{Badger:2017jhb,Abreu:2021fuk} and full-color~\cite{Agarwal:2023suw,DeLaurentis:2023nss,DeLaurentis:2023izi} two-loop five-parton QCD amplitudes as well as five-point amplitudes in $\mathcal{N}=4$ super-Yang--Mills theory~\cite{Abreu:2018aqd,Chicherin:2018yne} and $\mathcal{N}=8$ supergravity~\cite{Abreu:2019rpt,Chicherin:2019xeg}.
For four-jet production, the step from next-to-leading order~\cite{Bern:2011ep,Badger:2012pf} to NNLO requires two-loop six-parton amplitudes.

At six points, the hexagon bootstrap in planar $\mathcal{N}=4$ super-Yang--Mills theory exploits dual conformal symmetry to reduce the kinematic dependence of the scalar functions to three cross ratios~\cite{Gaiotto:2011dt,Dixon:2011pw,Dixon:2013eka,Caron-Huot:2016owq,Caron-Huot:2020bkp}.
A recent full-color bootstrap determined the symbols of the two-loop six-gluon finite remainders in this theory~\cite{Cao:2026qyl}. 
However, QCD amplitudes are more complicated and require a larger function space. For the two-loop six-gluon all-plus amplitude in QCD, the local planar integrand~\cite{Badger:2016Local} and analytic expressions~\cite{Dunbar:2016SixGluon,Dunbar:2017AllPlus, Dalgleish:2020FullColor} are known. 
At two loops, the complete set of planar six-point master integrals provides this function space~\cite{Henn:2021cyv,Henn:2024ngj,Abreu:2024fei,Henn:2025xrc,Liu:2026hdp}.
A bootstrap based on these functions fixed the maximal-weight symbols of the planar two-loop six-gluon QCD amplitudes for all maximally helicity-violating configurations~\cite{Carrolo:2025SixGluon,Carrolo:2026Prescriptive,Henn:2026xzd}.
More recently, the leading-color amplitudes at physical $2\to4$ phase-space points for all eight independent helicity configurations were computed numerically~\cite{Liu:2026mcj}. Beyond leading color, the two-loop $2\to4$ QCD amplitudes involve nonplanar integrals (see Refs.~\cite{Bourjaily:2019iqr,Bourjaily:2021IntegrandBasis} for works at the integrand level). These are essential for the full-color double-virtual contribution to NNLO four-jet production.

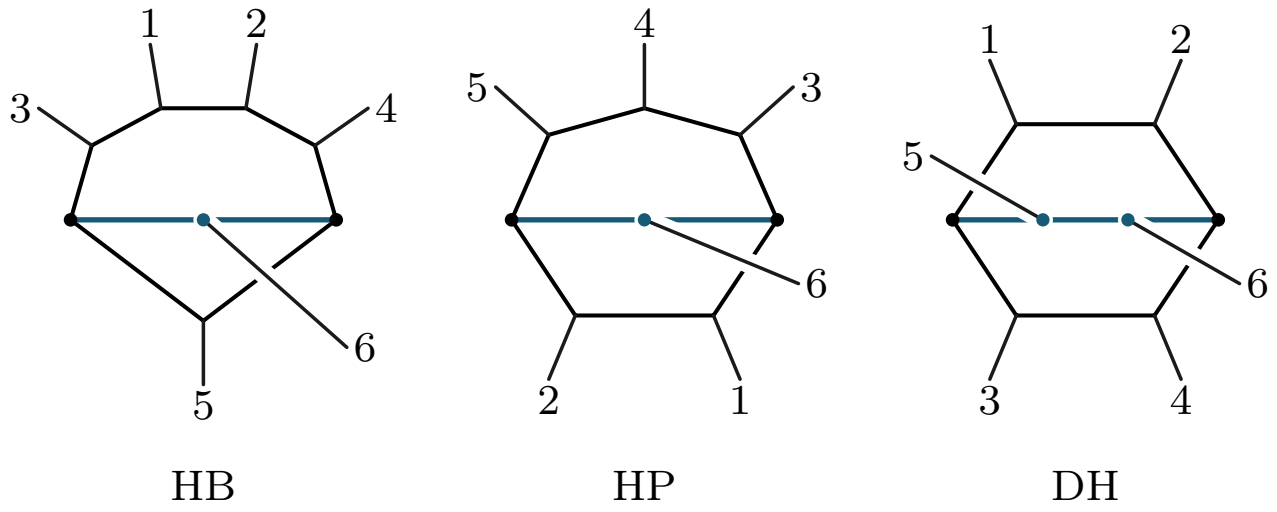
\begin{figure}[t]
\centering
\begin{tikzpicture}[x=1pt,y=1pt,line width=.76pt,line cap=round,
  line join=round,every node/.style={font=\footnotesize,inner sep=1pt},
  leg/.style={draw=black!90,line width=.66pt},
  crossleg/.style={leg,preaction={draw=white,line width=3.8pt}}]
\definecolor{route}{RGB}{23,90,118}
\newcommand{\junctions}{%
  \foreach \X in {-25,25} {\fill (\X,0) circle (1.28pt);}}
\begin{scope}
\draw (-25,0)--(-21,14)--(-8,21)--(8,21)--(21,14)--(25,0)
       --(0,-19)--cycle;
\draw[route,line width=1pt] (-25,0)--(25,0);
\draw[leg] (-21,14)--(-31,21) node[left] {$3$};
\draw[leg] (-8,21)--(-10,33) node[above] {$1$};
\draw[leg] (8,21)--(10,33) node[above] {$2$};
\draw[leg] (21,14)--(31,21) node[right] {$4$};
\draw[leg] (0,-19)--(0,-31) node[below] {$5$};
\draw[crossleg] (0,0)--(27,-24) node[right] {$6$};
\fill[route] (0,0) circle (1.25pt);
\junctions
\node at (0,-50) {HB};
\end{scope}
\begin{scope}[shift={(83,0)}]
\draw (-25,0)--(-18,16)--(0,21)--(18,16)--(25,0)--(13,-18)--(-13,-18)--cycle;
\draw[route,line width=1pt] (-25,0)--(25,0);
\draw[leg] (-18,16)--(-28,25) node[left] {$5$};
\draw[leg] (0,21)--(0,33) node[above] {$4$};
\draw[leg] (18,16)--(28,25) node[right] {$3$};
\draw[leg] (-13,-18)--(-18,-30) node[below] {$2$};
\draw[leg] (13,-18)--(18,-30) node[below] {$1$};
\draw[crossleg] (0,0)--(29,-12) node[right] {$6$};
\fill[route] (0,0) circle (1.25pt);
\junctions
\node at (0,-50) {HP};
\end{scope}
\begin{scope}[shift={(166,0)}]
\draw (-25,0)--(-13,18)--(13,18)--(25,0)--(13,-18)--(-13,-18)--cycle;
\draw[route,line width=1pt] (-25,0)--(25,0);
\draw[leg] (-13,18)--(-18,30) node[above] {$1$};
\draw[leg] (13,18)--(18,30) node[above] {$2$};
\draw[leg] (-13,-18)--(-18,-30) node[below] {$3$};
\draw[leg] (13,-18)--(18,-30) node[below] {$4$};
\draw[crossleg] (-8,0)--(-29,12) node[left] {$5$};
\draw[crossleg] (8,0)--(29,-12) node[right] {$6$};
\foreach \X in {-8,8} {\fill[route] (\X,0) circle (1.25pt);}
\junctions
\node at (0,-50) {DH};
\end{scope}
\end{tikzpicture}
\caption{Heptagon-box (HB), hexagon-pentagon (HP), and double-hexagon
(DH) routings. Numbers label outgoing legs. The central path carries both loop momenta. For DH we include only
pinches of the graph shown.}
\label{fig:graphs}
\end{figure}

In this Letter, we use the method of differential equations~\cite{Kotikov:1990kg,Gehrmann:1999as} to compute the nonplanar master integrals required for massless six-particle scattering through order $\epsilon^0$.
The relevant integral families are the heptagon-box (HB), hexagon-pentagon (HP), and double-hexagon (DH) shown in Fig.~\ref{fig:graphs}. Our agent-assisted framework \textsc{CANON}~\cite{Jian:2026ugp} constructs pure bases for over a thousand master integrals.
The agent selects a strategy for each sector, while symbolic algorithms test candidate bases~\cite{Lee:2014ioa,Meyer:2017joq,Dlapa:2020cwj,Henn:2020lye} using integration-by-parts reductions~\cite{Chetyrkin:1981qh,Laporta:2000dsw,Gluza:2010ws,Larsen:2015ped} and finite-field reconstruction~\cite{vonManteuffel:2014ixa,Peraro:2016wsq,Peraro:2019svx,Klappert:2019emp}.
From the resulting canonical differential equations~\cite{Henn:2013pwa,Henn:2014qga} in eight momentum-twistor variables~\cite{Hodges:2009hk,Badger:2013gxa}, we extract the alphabet and compute the symbols of the master integrals through weight four.

These results reveal a qualitative difference between the two-loop alphabets for massless five- and six-point scattering. At five points, permutations of the planar letters suffice to describe all nonplanar integrals~\cite{Gehrmann:2018yef,Chicherin:2017dob,Chicherin:2018mue,Chicherin:2018old,Chicherin:2020oor}.
At six points, by contrast, genuinely nonplanar letters first appear in the second symbol entry. Nevertheless, all nonplanar square roots are inherited from one-mass five-point integrals~\cite{Abreu:2020jxa,Canko:2020ylt,Abreu:2021smk,Kardos:2022tpo,Chicherin:2021dyp,Abreu:2023rco}.

Combining the planar and nonplanar families across all permutations, we construct a common basis of two-loop hexagon functions through weight four. The orbits of $57$ seeds under $S_6$ span the irreducible weight-four functions.
For numerical applications to four-jet production, we determine analytic boundary values at a common point in the physical $2\to4$ region.
The Chebyshev pseudospectral solver \textsc{CHESS}~\cite{Liu:2026cpf} then transports these values to other phase-space points with high precision.
For numerical approaches based on series expansions and auxiliary mass flow, see Refs.~\cite{Moriello:2019yhu,Hidding:2020ytt,Liu:2022chg,Armadillo:2022ugh}.

These integrals are essential building blocks for two-loop six-point massless amplitudes. Collider applications include, for example, full-color NNLO QCD predictions for four-jet production and virtual corrections to the loop-induced channel $gg\to gg\gamma\gamma$ in diphoton production with two jets.
The same integrals would also enter six-graviton amplitudes in $\mathcal{N}=8$ supergravity.

This paper is organized as follows. After introducing the kinematics and integral families, we construct bases of pure integrals and determine the alphabet and symbols.
We then present a basis of hexagon functions, derive analytic boundary values, and describe the numerical evaluation of the integrals. Results of this research, including family definitions, canonical basis, canonical differential equations, alphabet and boundary conditions, are available in the GitHub repository: 
\begin{center}
\small
\url{https://github.com/Alice-Shimada/2l6pnp-release}.
\end{center}

\section{Kinematics and integral families}

In this Letter we take six external momenta in exactly four dimensions, with $p_i^2=0$ and
$\sum_i p_i=0$, and write $s_I=(\sum_{i\in I}p_i)^2$.
The parity-odd orientation is fixed by
$\epsilon_{ijkl}=4i\det(p_i,p_j,p_k,p_l)$ with momenta as rows.
We use the momentum-twistor matrix $Z(x_1,\ldots,x_8)$ of
Eq.~\eqref{eq:twistor} to solve the Gram constraint~\cite{Henn:2021cyv}.

We work in the physical $1,2 \to 3,4,5,6$ scattering region, where $-p_1,-p_2$
are incoming ($p_1^0,p_2^0 < 0$) and $p_3,\dots,p_6$ are outgoing
($p_a^0 > 0$). In this region the two- and three-particle Mandelstam invariants satisfy
\begin{align}
&s_{12} > 0,
s_{ab} > 0,
s_{ia} < 0, \label{eq:phys-s2} \\
&s_{12a} = s_{bcd} > 0,
s_{1ab} = s_{2cd} < 0, \label{eq:phys-s3}
\end{align}
for $i \in \{1,2\}$ and any distinct $a,b,c,d \in \{3,4,5,6\}$.

Let $\Delta_k(i_1,\dots,i_k) = \det(2\,p_{i_a}\!\cdot p_{i_b})_{a,b=1}^{k}$
denote the $k\times k$ Gram determinant of external momenta.
Four-dimensionality enforces $\Delta_5 = 0$ for every five-momentum subset.
Generic real Minkowski kinematics in $\mathbb{R}^{1,3}$ with signature $(+,-,-,-)$
requires the nondegenerate principal minors to alternate as
\begin{equation}
\Delta_2(i,j) < 0, \quad
\Delta_3(i,j,k) > 0, \quad
\Delta_4(i,j,k,l) < 0.
\label{eq:phys-gram}
\end{equation}
The nontrivial Minkowski condition is $\Delta_4(i,j,k,l) < 0$. 
Since $\Delta_4(i,j,k,l) = \epsilon_{ijkl}^2 < 0$, every $\epsilon_{ijkl}$ is purely
imaginary in the physical region. Space parity flips all fifteen $\epsilon_{ijkl}$
together while leaving all $s_I$ and $\Delta_k$ unchanged. Without loss of generality, we may choose the parity sheet with $\operatorname{Im} \epsilon_{1234}>0$.

With $D=4-2\epsilon$ for loop momenta $\ell_1,\ell_2$ and $D_j=q_j^2$, our normalization is
\begin{equation}
 I_{\boldsymbol a}[N]=e^{2\gamma_E\epsilon}
 \int\prod_{r=1}^2\frac{d^D\ell_r}{i\pi^{D/2}}\,
 \frac{N}{\prod_{j=1}^9(D_j+i0)^{a_j}} .
 \label{eq:measure}
\end{equation}
Two irreducible scalar products~\cite{Henn:2021cyv,Bargiela:2025FiniteBasis} enter $N$ through the auxiliary
squares defined in Sec.~\ref{app:families}.
Integration-by-parts reduction with \textsc{Kira}~\cite{Maierhofer:2017gsa,Klappert:2020nbg,Lange:2025fba} and \textsc{FIRE}~\cite{Smirnov:2019qkx,Smirnov:2025prc}, \textsc{NeatIBP}~\cite{Wu:2023NeatIBP,Wu:2025NeatIBP} and \textsc{FiniteFlow}~\cite{Peraro:2019svx} gives the systems in
Table~\ref{tab:systems}.  %
For DH, we prove the decoupling of the top sector through finite order for numerators regular at $\epsilon=0$ by constructing a complete basis of 45 evanescent numerators
on the $D$-dimensional maximal cut subject to Yang--Mills power
counting, following the methods of Refs.~\cite{Gambuti:2023Finite,Abreu:2024fei}. As shown in Eq.~\eqref{eq:dh-evanescent} of the Supplemental Material, the
corresponding evanescent integrals are $\mathcal O(\epsilon)$, so that the
nine-propagator sector gives no independent contribution through
order $\epsilon^0$. We therefore restrict ourselves to the $569$ DH
masters with at most eight propagators, which form a closed d-log system
under differentiation.

\section{Pure integrals}

For each family $F$,
let $J_F$ denote a basis of pure master integrals of uniform
transcendental weight (UT). In this basis the differential
equations take the canonical form~\cite{Henn:2013pwa,Henn:2014qga}
\begin{equation}
 dJ_F=\epsilon\,\Omega_F J_F,\qquad
 \Omega_F=\sum_\alpha R^F_\alpha\,d\log L_\alpha .
 \label{eq:de}
\end{equation}
Here the residue matrices $R^F_\alpha$ have constant rational
entries and the letters $L_\alpha$ depend only on the kinematics.
For a reference basis $I$ with $dI=A I$, the transformation
$J_F=T I$ obeys
\begin{equation}
 (dT+T A)T^{-1}=\epsilon\,\Omega_F .
 \label{eq:change}
\end{equation}

\begin{table}[tb]
\caption{Sectors and master integrals in each family, counting shared
subgraphs separately. The last two columns give the number of nonzero
residue matrices in Eq.~\eqref{eq:de} and the dimension of their
span over $\mathbb Q$.}
\label{tab:systems}
\centering
\begin{ruledtabular}
\begin{tabular}{lrrrr}
Family & Sectors & Masters & Letters & Rank\\
\hline
HB & 141 & 223 & 144 & 141\\
HP & 204 & 426 & 221 & 220\\
DH & 230 & 569 & 273 & 273\\
\end{tabular}
\end{ruledtabular}
\end{table}

\textsc{CANON}~\cite{Jian:2026ugp} automatically constructs $T$ sector by
sector, starting from the simplest subtopologies. Most basis elements follow by mapping subgraphs
to known lower-point or planar six-point
integrals~\cite{Abreu:2020jxa,Abreu:2021smk,Henn:2024ngj,Abreu:2024fei} (Sec.~\ref{sm:UT}).

For each remaining sector, the agent selects a strategy for
bringing the diagonal block to canonical form. Depending on the
sector, this involves constructing $d\log$ integrands on maximal
cuts~\cite{Henn:2020lye,Dlapa:2021Baikov}, identifying Gram-determinant numerators~\cite{Chicherin:2018old,Henn:2021cyv},
or applying rational transformations to the differential equations~\cite{Lee:2014ioa,Meyer:2016Canonical,Meyer:2017joq}.
The uncut equations then fix the coefficients of lower-sector
integrals, which vanish on the maximal cut. Symbolic algorithms
perform the IBP reductions and verify the resulting basis.%
\footnote{In the absence of analytic reductions for these families,
private \textsc{CANON} modules carry out the construction using
only numerical IBP reductions.}

\begin{figure*}[t]
\centering
\includegraphics[width=0.97\textwidth]{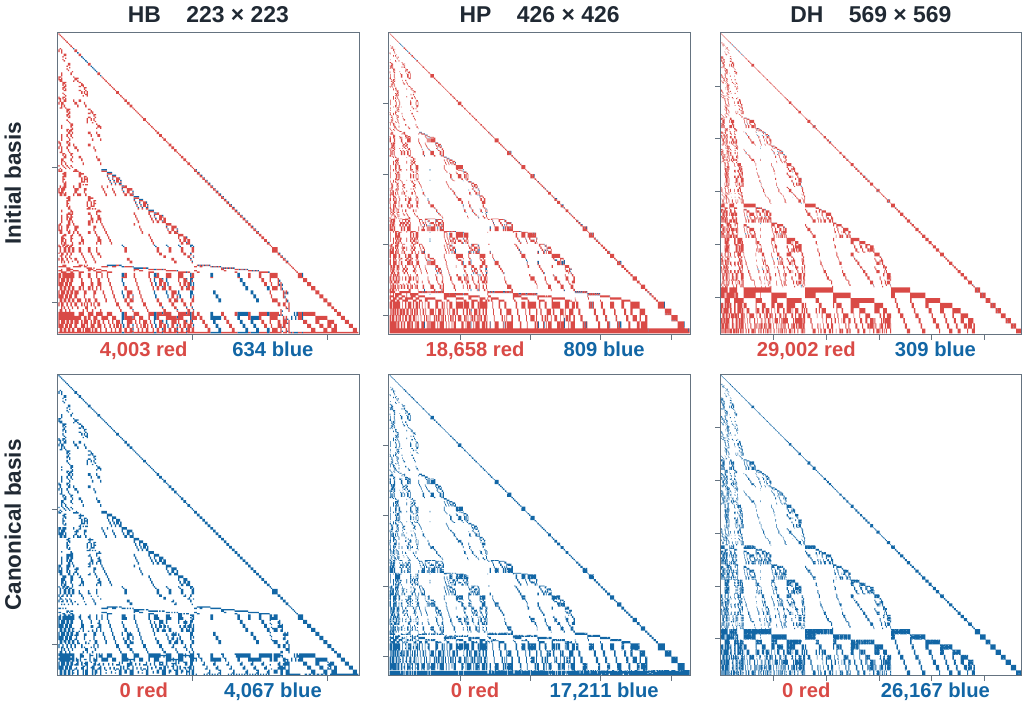}
\caption{Differential equations in the \textsc{Kira} basis (top)
and the UT basis (bottom) at $x=(673,191,419,163,283,947,241,277)$.
Rows run downwards, columns to the right, with ticks every 100 masters.
White denotes zero in all eight derivatives. For each occupied
position we divide the eight entries by $\epsilon$. Blue means
that all eight quotients are independent of $\epsilon$, red that
at least one still depends on it. Counts refer to matrix positions.}
\label{fig:profile}
\end{figure*}

The following examples illustrate the main challenges in
constructing canonical bases for the three families.

\emph{Heptagon-box.}---For $k=\ell_1+p_1+p_3$, the box cut
yields a factor $1/H$ at $\epsilon=0$, where
\begin{equation}
 H=(2k\cdot p_5)(2k\cdot p_6)-s_{56}k^2 .
\end{equation}
The remaining cuts yield a factor
$1/(\epsilon_{1234}\mu_{11})$ up to an overall constant.
The numerator
\begin{equation}
 N_{\rm HB}=\epsilon^4\epsilon_{1234}\,\mu_{11}H
 \label{eq:hb}
\end{equation}
thus gives a constant leading singularity, yet vanishes
on strictly four-dimensional cuts since
$\mu_{11}=(\ell_1^\perp)^2$.

\emph{Hexagon-pentagon.}---The maximal cut leaves contact
terms undetermined. Two primitive numerators require the
corrections
\begin{equation}
 -\frac{D_7G_{11}}{s_{12}},\qquad
 \frac{D_4G_{12}}{s_{345}-s_{12}},
 \label{eq:contact}
\end{equation}
up to a common factor of $\epsilon^4$, where
$G_{ab}=\det(v_i^{(a)}\cdot v_j^{(b)})$ with
$v^{(a)}=(\ell_a,p_3,p_4,p_5,p_6)$.
These terms vanish on the maximal cut but remove the
order-$\epsilon^0$ couplings of four top-sector integrals
to lower sectors.

\emph{Double-hexagon.}---The eight-propagator sectors form
two symmetry orbits. For the sector obtained by pinching
$D_9$, three of the ten pure numerators vanish identically
in four dimensions (Sec.~\ref{sm:UT}).

As exemplified by the HP family, a canonical basis on the
maximal cut need not yield canonical differential equations
for the full system. The \textsc{CANON} workflow therefore
verifies $\epsilon$ factorization of the uncut differential
equations in all kinematic directions at generic points,
keeping $\epsilon$ symbolic (Fig.~\ref{fig:profile}).
The reconstructed $d\log$ forms were further checked
against the differential equations to high
numerical precision after matching the square-root branches.

\section{Alphabet and symbology}

Having cast the HB, HP, and DH systems into canonical form, we read off their
analytic structure from the logarithmic one-forms $d\log L_\alpha$ in
Eq.~\eqref{eq:de} (see also Refs.~\cite{Chicherin:2020umh,He:2024fij}).
Unlike at five points, where all nonplanar integrals lie within the $S_5$
closure of the planar alphabet, crossing planar letters does not suffice at six
points. At the fixed ordering of Fig.~\ref{fig:graphs}, the three families span
$438$ independent one-forms: $316$ lie in the span of permutations of the
planar alphabet~\cite{Henn:2021cyv,Henn:2024ngj,Abreu:2024fei,Henn:2025xrc},
while $122$ arise from genuinely nonplanar sectors. Closing these seeds under
$S_6$ yields $4599 = 2799 + 1800$ independent directions, whose exact $S_6$
relations hold once planar shifts induced by permuting nonplanar
representatives are retained.

As a cross-check, we verified that all symbol letters of the full-color two-loop six-gluon $\mathcal{N}=4$ super-Yang-Mills amplitudes in Ref.~\cite{Cao:2026qyl} lie within this $S_6$-closed alphabet.

Despite the new nonplanar letters, no new class of square roots appears. Every
algebraic one-form is built from three known K\"all\'en families,
$\lambda(a,b,c)=a^2+b^2+c^2-2ab-2ac-2bc$:
\begin{gather}
 \Delta_{ij|kl|mn}=\sqrt{\lambda(s_{ij},s_{kl},s_{mn})},
 \label{eq:Kallen}\\
 F_{4,ijk|lmn}=\sqrt{\lambda(\epsilon_{ijkl}s_{mn},\epsilon_{ijkm}s_{ln},\epsilon_{ijkn}s_{lm})},
 \label{eq:F4}\\
 \Sigma_{5,ij|kl|mn}\!=\!\sqrt{\lambda\!\left(s_{km}s_{ln},s_{kn}s_{lm},-s_{kl}(s_{ij}\!-\!s_{mn})\right)}.
 \label{eq:Sigma5}
\end{gather}
The three-mass-triangle roots $\Delta$ and six-point roots $F_4$ lie entirely
within the planar space, whereas every genuinely nonplanar root is a one-mass
five-point root $\Sigma_5$~\cite{Abreu:2021smk} with massive leg $p_i+p_j$.
Note that exchanging the two sheets of a scalar root $\sqrt{R}$ inverts
$W_{\rm alg}=(A+\sqrt{R})/(A-\sqrt{R})$ and reverses its $d\log$, which is
distinct from space parity (fixing $\sqrt{R}$ while reversing every $\epsilon_{ijkl}$).

\begin{table}[tb]
\caption{Fixed-order symbol ranks by family. The joint last-entry
rank $r_w$ becomes $r_w^{\rm np}$ modulo planar forms.}
\label{tab:symbols}
\centering
\begin{ruledtabular}
\begin{tabular}{crrrrr}
$w$ & HB & HP & DH & $r_w$ & $r_w^{\rm np}$\\
\hline
1 & 12 & 14 & 16 & 21 & 0\\
2 & 61 & 84 & 104 & 149 & 20\\
3 & 174 & 254 & 318 & 322 & 107\\
4 & 220 & 387 & 515 & 403 & 107\\
\end{tabular}
\end{ruledtabular}
\end{table}

Not every connection letter survives in the integrals through weight four.
Expanding $J_F=\sum_{w\ge 0}\epsilon^w J_F^{(w)}$, Eq.~\eqref{eq:de} generates
the ordinary symbols~\cite{Goncharov:2010jf,Duhr:2012fh,Duhr:2019tlz}
recursively; Table~\ref{tab:symbols} summarizes the resulting symbol ranks and
joint last-entry ranks $r_w$ (together with their nonplanar projections
$r_w^{\rm np}$). All weight-one entries are ordinary Mandelstam channels
($r_1^{\rm np}=0$), reflecting physical branch cuts, whereas nonplanar letters
already enter in the second slot ($r_2^{\rm np}=20$). The six-propagator master
$J_{\mathrm{HB},160}$ illustrates this: in terms of
\begin{equation}
 U=\frac{s_{35}s_{45}}{s_{123}s_{124}},\qquad
 V=\frac{s_{36}s_{46}}{s_{123}s_{124}} ,
 \label{eq:uv}
\end{equation}
with $z\bar z=U$, $(1-z)(1-\bar z)=V$, and numerator
$16\epsilon^4\rho$ where $\rho=s_{123}s_{124}(z-\bar z)$ satisfies
$\rho^2=\Sigma_{5,12|56|34}^2$, its weight-two symbol collapses to
\begin{equation}
 \mathcal S^{(2)}_{\rm HB,160}
 =16\times\left(U\otimes\frac{1-z}{1-\bar z}
  +V\otimes\frac{\bar z}{z}\right),
 \label{eq:example}
\end{equation}
whose second entries resolve the two sheets of this nonplanar root. At higher
weights two simplifications stand out: every $F_4$ letter drops out completely
through weight four~\cite{Henn:2025xrc,Liu:2026hdp}, and all genuinely
nonplanar last-entry directions already saturate by weight three
($r_3^{\rm np}=r_4^{\rm np}=107$), so every new direction at weight four can be
chosen planar.

For four-dimensional external kinematics, our alphabet captures all
but four of the Landau singularities identified for the HP and DH
families in Ref.~\cite{Chestnov:2026Landau}. The four exceptions
arise from the DH top sector, which
makes no independent contribution to two-loop gauge-theory amplitudes
through order $\epsilon^0$. Remarkably, imposing the four-dimensional constraint  leads to drastic simplifications
of the singularities. For instance,
the HP singularity polynomial $P^{5543}$~\cite{Chestnov:2026Landau}, with $5543$ monomials in generic kinematics, reduces to
\begin{equation}
 P^{5543}=F_{4,345|126}^{4}
 =W_8^4 W_{11}^4\,.
\end{equation}
Here $F_{4,345|126}$ is defined in Eq.~\eqref{eq:F4}. The corresponding letters are
\begin{equation}
 W_{8}=\frac{F_{4,345|126}}{\epsilon_{3456}}\,,\qquad
 W_{11}=\epsilon_{3456}\,.
\end{equation}

\section{Hexagon functions}

In six-point amplitude calculations, all crossings of planar and nonplanar
master integrals enter together, motivating a unified functional basis
analogous to the five-point pentagon functions~\cite{Chicherin:2020oor}.
Combining the two planar families~\cite{Henn:2025xrc,Liu:2026hdp} with HB, HP,
and the proper sectors of DH, we define the weight-$w$ hexagon function space
as the $\mathbb{Q}$-span of $J_F^{(w)}$ over all $1687$ masters and all $S_6$
permutations on the physical branch anchored at $P_A$.

\begin{table}[tb]
\caption{Two-loop hexagon functions. The planar $D_6$ row counts
full functions for one ordering and its dihedral images. Pairs give even/odd
counts under space parity.}
\label{tab:hexagon}
\centering
\begin{ruledtabular}
\begin{tabular}{lrrrr}
Weight $w$ & 1 & 2 & 3 & 4\\
\hline
Planar $D_6$ & 9 & 60 & 273 & 654\\
$S_6$ symbols & 25 & 535 & 6190 & 25285\\
Full functions & 25 & 536 & 6206 & 25326\\
\quad Even/odd & 25/0 & 491/45 & 5696/510 & 17751/7575\\
Irreducible & 25 & 255 & 2545 & 15525\\
\quad Even/odd & 25/0 & 210/45 & 2035/510 & 10470/5055\\
Minimum seeds & 2 & 5 & 14 & 57\\
\quad Even/odd & 2/0 & 4/1 & 13/1 & 49/8\\
\end{tabular}
\end{ruledtabular}
\end{table}

Table~\ref{tab:hexagon} compares this $S_6$-closed space with the planar $D_6$
basis. Keeping physical boundary constants at $P_A$ captures functional
independence invisible to the ordinary symbol, while quotienting out
lower-weight products and pure periods compresses the weight-four irreducible
space to the $S_6$ orbits of just $57$ seeds ($49$ even and $8$ odd), built as
rational combinations of same-weight UT coefficients that saturate the
multiplicity bound in each parity sector. Across all five
families and all permutations through weight four, only $3716$ of the $4599$
$d\log$ coordinates enter the symbols, and every six-point $F_4$ letter remains
absent. Away from $P_A$, the full functions are evaluated by transport along
the physical branch [Eq.~\eqref{eq:transport}].

\section{Boundary values and numeric evaluations}

Reconstructing the full functions on a physical sheet requires fixing the
integration constants---including terms proportional to $i\pi$ and
$\zeta_n$---at a common generic base point $P_A$ in the real
$1,2\to 3,4,5,6$ scattering region (defined explicitly in
Sec.~\ref{sm:checks}). At $P_A$, all $2\to 4$ sign and Gram conditions hold,
every letter is finite and nonzero, and the Feynman $+i0$ prescription selects
$\log(-s-i0)=\log|s|-i\pi\,\theta(s)$ with principal scalar square roots
followed continuously along each path.

Evaluating all three coupled nonplanar systems directly at a generic
eight-variable physical point via auxiliary-mass flow is demanding: while we
cross-checked the full HB family against \textsc{AMFlow}~2.0~\cite{Huang:2026amf},
the larger HP and DH systems exceed what it can evaluate to high precision in
affordable time. We therefore determine the boundary vectors
$b_{w,F}=J_F^{(w)}(P_A)$ recursively in weight by combining on-shell BCFW
shifts~\cite{Britto:2004ap,Britto:2005fq} with regularity at spurious
singularities~\cite{Henn:2013tua}. Deforming two external momenta along a
one-parameter ray $\hat{p}_i(z)=p_i+z\,q$, $\hat{p}_j(z)=p_j-z\,q$ (with
$q^2=q\cdot p_i=q\cdot p_j=0$) preserves four-dimensional on-shell kinematics
while keeping all Mandelstam invariants affine in $z$. Pulling
Eq.~\eqref{eq:de} back from $P_A$ ($z=0$) to a spurious singularity $Q$
($z=z_Q$) integrates directly into shuffle-regularized Goncharov
polylogarithms (GPLs)~\cite{Chen:1977oja,Goncharov:1998kja,Vollinga:2004sn}. On
the physical sheet---certified along each ray by $\operatorname{Im}\mathcal{F}<0$
for the second Symanzik polynomial---no integral may diverge where an
unphysical letter vanishes away from physical Landau thresholds. Letting
$R_Q^F$ denote the residue of the pulled-back connection $\Omega_F$ in a local
coordinate $\xi$ vanishing at $Q$, the vanishing of the weight-$(w+1)$
coefficient of $\log\xi$ enforces
\begin{equation}
0=R_Q^F\!\left[b_{w,F}+\operatorname{Reg}\!\int_0^{z_Q}\!\Omega_F J_F^{(w-1)}\right],
\label{eq:reg-bc}
\end{equation}
fixing a rational projection of $b_{w,F}$ from lower-weight solutions.
Collecting rays across shift pairs yields a rational system of corank one in
each family, so every boundary constant through weight four is uniquely fixed
up to a single elementary one-scale sunrise integral.

Evaluating the resulting exact GPL boundary expressions with
\texttt{GiNaC}~\cite{Vollinga:2004sn} and
\texttt{NumPolyLog}~\cite{munuxi:NumPolyLog} yields $50$-digit boundary values
at $P_A$, validated by independent higher-precision checks
(Sec.~\ref{sm:checks}). Along any nonsingular path $\gamma$ from $P_A$ to
another physical point $P$, the canonical solution evolves as
\begin{equation}
J_F(P) = \mathbb{P}\exp\!\left(\epsilon\int_{\gamma}\Omega_F\right)
\sum_{w=0}^{4}\epsilon^w b_{w,F} + \mathcal{O}(\epsilon^5),
\label{eq:transport}
\end{equation}
which we evaluate numerically across the physical region using
\textsc{CHESS}~\cite{Liu:2026cpf} (see Sec.~\ref{sm:checks} for transport
benchmarks).

\section{Conclusion}

In this Letter, we have completed the calculation of massless two-loop six-point master integrals through weight four for two-loop six-particle massless scattering amplitudes. Our agent-assisted framework \textsc{CANON}~\cite{Jian:2026ugp} played a central role in constructing pure bases for all three nonplanar families. The agent selected a strategy for each sector, and symbolic algorithms verified the $\epsilon$ factorization of the differential equations.

From the canonical equations we extracted the alphabet and computed the symbols through weight four. At five points, permutations of the planar alphabet suffice. However, at six points, genuinely nonplanar letters first appear in the second symbol entry. 

We also determined exact polylogarithmic boundary values at $P_A$ in the physical $2\to4$ region. Using \textsc{CHESS}~\cite{Liu:2026cpf}, we transported these values to other phase-space points. Combining the planar and nonplanar families, we constructed a common basis of hexagon functions through weight four. The $S_6$ orbits of $57$ seeds span the irreducible weight-four functions. These integrals enter, for example, full-color NNLO QCD predictions for four-jet production and two-loop calculations of the $gg\to gg\gamma\gamma$ background in diphoton searches with two jets. They also provide building blocks for two-loop six-graviton amplitudes in $\mathcal{N}=8$ supergravity.

\section{Acknowledgement}
We are sincerely grateful to Johannes Henn for providing novel ideas and numerical cross-checks of the boundary conditions. We thank Dmitry Chicherin, Xin Guan, Xiao Liu, Zhifeng Liu, Zihao Wu, Yingxuan Xu for fruitful discussions. Yuanche Liu is supported by NSFC through Grant No. 124B1014. Yu Wu is supported by ANR-24-CE31-799. Yang Zhang is supported by the National Natural Science Foundation of China (No. 12575078 and 12247103).

\textit{Disclaimer}: Generative AI was used to perform calculations and prepare the manuscript. In the \textsc{CANON} workflow, we used the GPT-6 Astra and Sol models to construct canonical bases automatically. The authors independently checked all differential equations without using language models, reviewed and revised the entire manuscript, and take responsibility for its contents.

\bibliography{references}

\onecolumngrid
\clearpage
\section*{Supplemental Material}
\twocolumngrid
\setcounter{secnumdepth}{1}
\setcounter{section}{0}
\renewcommand{\thesection}{S\arabic{section}}
\renewcommand{\theHsection}{supp.\arabic{section}}

\onecolumngrid

\section{Definition of the integral families}
\label{app:families}

The momentum-twistor matrix for the ordering in Fig.~\ref{fig:graphs} is
\begin{equation}
Z =
\begin{pmatrix}
1 & 0 & \frac{1}{x_1} & \frac{1}{x_1} + \frac{1}{x_1 x_2} & \frac{1}{x_1} + \frac{1}{x_1 x_2} + \frac{1}{x_1 x_2 x_3} & \frac{1}{x_1} + \frac{1}{x_1 x_2} + \frac{1}{x_1 x_2 x_3} + \frac{1}{x_1 x_2 x_3 x_4} \\
0 & 1 & 1 & 1 & 1 & 1 \\
0 & 0 & 0 & \frac{x_5}{x_2} & x_6 & 1 \\
0 & 0 & 1 & 1 & x_7 & 1 - \frac{x_8}{x_5}
\end{pmatrix}.
\label{eq:twistor}
\end{equation}

With all external momenta outgoing, we set $D_j=q_j^2$ for each routing in
Fig.~\ref{fig:graphs}. Only $D_1,\ldots,D_9$ occur as propagators, with the
measure and $+i0$ prescription of Eq.~\eqref{eq:measure}.
The auxiliary squares $D_{10},D_{11}$ represent the two irreducible scalar products
modulo the propagators at generic kinematics. Their powers enter only the numerator $N$.

\begin{center}
\renewcommand{\arraystretch}{1.1}
\begin{tabular*}{0.96\textwidth}{@{\extracolsep{\fill}}lccc@{}}
\hline\hline
 & HB & HP & DH\\
\hline
$q_1$ & $\ell_1$ & $\ell_1$ & $\ell_1$\\
$q_2$ & $\ell_1+p_1$ & $\ell_1+p_5$ & $\ell_1+p_1$\\
$q_3$ & $\ell_1-p_2$ & $\ell_1+p_5+p_4$ & $\ell_1-p_2$\\
$q_4$ & $\ell_1+p_1+p_3$ & $\ell_1+p_5+p_4+p_3$ & $\ell_2$\\
$q_5$ & $\ell_1-p_2-p_4$ & $\ell_2$ & $\ell_2+p_3$\\
$q_6$ & $\ell_2$ & $\ell_2+p_2$ & $\ell_2-p_4$\\
$q_7$ & $\ell_2+p_5$ & $\ell_2+p_2+p_1$ & $\ell_1+\ell_2+p_1+p_3+p_5$\\
$q_8$ & $\ell_1-\ell_2+p_1+p_3$ & $\ell_1+\ell_2$ & $\ell_1+\ell_2+p_1+p_3$\\
$q_9$ & $\ell_1-\ell_2+p_1+p_3+p_6$ & $\ell_1+\ell_2-p_6$ & $\ell_1+\ell_2-p_2-p_4$\\
\hline
$q_{10}$ & $\ell_2+p_1$ & $\ell_1+p_2$ & $\ell_1+p_5$\\
$q_{11}$ & $\ell_2+p_2$ & $\ell_2+p_5$ & $\ell_1+p_6$\\
\hline
Upper path & $4,2,1,3,5$ & $-1,-2,-3,-4$ & $2,1,3$\\
Lower path & $-6,-7$ & $-5,-6,-7$ & $5,4,6$\\
Central path & $-8,-9$ & $8,9$ & $-8,-7,-9$\\
\hline\hline
\end{tabular*}
\end{center}

The last three rows give the momenta from left to right in Fig.~\ref{fig:graphs},
with $\pm j$ denoting $\pm q_j$. At each external leg the momentum decreases
by the outgoing $p_i$. For HB, $k=q_4$ in the box cut, with
$q_8=k-\ell_2$ and $q_9=k-\ell_2+p_6$.
The HP contact terms in Eq.~\eqref{eq:contact} cancel lines $7$ and $4$,
respectively. On the DH central path we write $k=q_8$.
\par\vspace{1.1\baselineskip}

\section{Decoupling of DH top sector}
\label{app:dh-reduction}

Consider the massless DH in
Fig.~\ref{fig:graphs} with nine simple propagators, generic
four-dimensional external momenta and loop momenta in
$D=4-2\epsilon$ dimensions. For any numerator $N$
satisfying Yang--Mills power counting, there exist
numerators $R_j$ such that
\begin{equation}
 I_{\boldsymbol 1}[N]
 =\sum_{j=1}^9 I_{\boldsymbol 1-\boldsymbol e_j}[R_j]
 +\mathcal O(\epsilon),
 \label{eq:dh-pinches}
\end{equation}
where $\boldsymbol e_j$ denotes the $j$th unit vector.
The coefficients of $N$ and $R_j$ are regular at $\epsilon=0$.
Thus, the DH top sector makes no independent contribution
through finite order.

\emph{Proof.}---We construct a complete basis of 45 evanescent numerators
on the maximal cut and show that their integrals are of
order $\epsilon$.

On the $D$-dimensional maximal cut, all loop scalar products
are polynomials in the two irreducible scalar products
\begin{equation}
 x=\ell_1\cdot p_3,\qquad y=\ell_2\cdot p_1.
\end{equation}
Yang--Mills power counting bounds the total degree by eight,
leaving 45 independent monomials.

Let $\mu_{ij}=\ell_i^\perp\cdot\ell_j^\perp$ denote the
extra-dimensional scalar products and define the normalised
mixed Gram determinant by
\begin{equation}
 [v_1,v_2,v_3,v_4]\equiv
 \frac{\det\!\left(2v_i\cdot p_j\right)_{i,j=1}^{4}}
      {\Delta_4(1,2,3,4)}.
\end{equation}
The basic building blocks are
\begin{equation}
\begin{aligned}
 H_0&=\mu_{11}\mu_{22}-\mu_{12}^2,\\
 H_i&=\mu_{12}(\mu_{ii}+\mu_{12}),\qquad i=1,2,\\
 Q&=\mu_{11}[\ell_2,p_3,p_4,p_1][k,p_5,p_6,p_1],\\
 R&=\mu_{22}[\ell_1,p_1,p_2,p_3][k,p_5,p_6,p_3].
\end{aligned}
\end{equation}
With the notation
\begin{equation}
\begin{aligned}
 B_d&=(x^iy^j)_{i+j\le d},\qquad L=(1,x,y,x^2),\\
 X&=(\ell_1+\ell_2)\cdot p_3,\\
 Y&=(\ell_1+\ell_2)\cdot p_1,
\end{aligned}
\end{equation}
the 45 evanescent numerators are given by
\begin{equation}
\begin{gathered}
 H_0 B_4,\quad H_1(B_3,x^2Xy,xXy^2,Xy^3,y^3Y),\\
 H_2L,\quad Q(L,xy,x^3,x^2y,x^2Xy),\quad RL .
\end{gathered}
\label{eq:dh-evanescent-basis}
\end{equation}
The completeness of this basis on the maximal cut was verified
using \textsc{Singular}~\cite{Singular} at several generic kinematic points.

We next show that each basis integral is of order $\epsilon$.
It follows from the Schwinger parameter representation that
\begin{equation}
 I_{\boldsymbol 1}[N_m]
 =(D-4)J_m(\epsilon)
 =-2\epsilon J_m(\epsilon).
 \label{eq:dh-evanescent}
\end{equation}
It remains to establish the finiteness of $J_m$.
To this end, we consider a kinematic region in which the real
parts of all nonzero coefficients of the second Symanzik
polynomial $\mathcal F$ have the same sign. To analyse the remaining projective integrals, the integration
domain is divided into nine sectors according to which
Schwinger parameter $\alpha_j$ is largest. In each sector,
we introduce the variables $u_i=\alpha_i/\alpha_j\in[0,1]$
for $i\neq j$. The weighted arithmetic--geometric mean
inequality yields the following bound on the resulting
integrands at $\epsilon=0$:
\begin{equation}
 C\prod_{i\neq j}u_i^{-6/7}.
\end{equation}
The additional factor
$\mathcal U^{3\epsilon}\mathcal F^{-2\epsilon}$
preserves integrability for sufficiently small $|\epsilon|$.
The parameter integrals therefore converge uniformly in a
neighbourhood of $\epsilon=0$, establishing the finiteness
of $J_m(\epsilon)$. Analytic continuation then gives
$I_{\boldsymbol 1}[N_m]=\mathcal O(\epsilon)$
at generic kinematics.

Finally, completeness on the maximal cut implies
\begin{equation}
 N=\sum_{m=1}^{45}c_m N_m+\sum_{j=1}^9 D_jR_j,
\end{equation}
since $D_1,\ldots,D_9,x,y$ form a system of affine coordinates.
The change of basis is independent of $\epsilon$ and thus
preserves the regularity of the coefficients. Substituting
this decomposition into the integral and using
Eq.~\eqref{eq:dh-evanescent} proves
Eq.~\eqref{eq:dh-pinches}.\hfill$\square$
\section{Construction of pure integrals}
\label{sm:UT}

Pinching a line can combine two massless legs into a massive leg.
This observation lets us import pure five-point integrals with one
off-shell leg~\cite{Abreu:2020jxa,Abreu:2021smk}\footnote{This process is performed semi-automatically by the \textsc{CANON} workflow with a private symmetry-mapping module.}. They account for
206 of the 223 HB masters. Six more follow by relabeling planar
six-point integrals. For the remaining eleven we construct
numerators using Gram determinants and successive cuts of the two
loops. In HP we reuse 416 integrals, adding three in a single
eight-line sector and seven on the unpinched graph. Of the 569
DH integrals, 464 descend from lower multiplicities. The other
105 include chiral numerators and Gram determinants involving
both external and loop momenta.

In DH, the nine eight-propagator subtopologies form two symmetry orbits.
Pinching a middle propagator fuses two massless legs into an off-shell leg,
leaving a five-point one-mass double pentagon whose nine masters are fixed by
its maximal-cut leading singularities, normalized by three-mass-triangle and
five-point Gram square roots. Pinching any of the six junction-adjacent lines
gives a genuine six-point sector with ten masters, all realized by local
numerators without contact tails. For the sector with
$D_9 = (\ell_1+\ell_2-p_2-p_4)^2$ pinched, seven numerators probe the
four-dimensional maximal cut: four chiral traces (two parity-even/odd pairs)
that isolate individual cut branches with unit leading singularities, and three
bilinear or cofactor-Gram numerators that remove double poles at infinity and
span the remaining four-dimensional residues. The remaining three vanish in
four dimensions and project onto the $(-2\epsilon)$-dimensional loop subspace,
\begin{gather}
\epsilon^4 \mu_{12}(\epsilon_{1345} s_{12} - \epsilon_{1235} s_{34}), \nonumber\\
\epsilon^4 \epsilon_{1235} s_{34}(\mu_{11}+\mu_{12}), \qquad
\epsilon^4 \epsilon_{1345} s_{12}(\mu_{12}+\mu_{22}),
\end{gather}
where $\mu_{ab}=\ell_a^\perp\!\cdot\ell_b^\perp$ as in Sec.~\ref{app:dh-reduction}.

\section{Physical boundary values and numerical benchmarks}
\label{sm:checks}
\setcounter{table}{0}
\renewcommand{\thetable}{S\arabic{table}}
\renewcommand{\theHtable}{supp.\arabic{table}}
\noindent\textit{Kinematics.}---In the order
$\mathbf{s}=(s_{12},s_{23},s_{34},s_{45},s_{56},s_{61},s_{123},s_{234},s_{345})$,
our common boundary point is
\begin{equation}
 \mathbf{s}(P_A)=(3600,-1740,800,500,800,-780,1800,-1000,1800),\qquad
 \epsilon_{1234}(P_A)=144000\,i .
 \label{eq:PA-mandelstam}
\end{equation}
At $P_A$ the two-particle channels and one triple from each complementary pair read
\begin{align*}
 (s_{12},s_{13},s_{14},s_{15},s_{16})&=(3600,-60,-1740,-1020,-780),\\
 (s_{23},s_{24},s_{25},s_{26},s_{34})&=(-1740,-60,-780,-1020,800),\\
 (s_{35},s_{36},s_{45},s_{46},s_{56})&=(500,500,500,500,800),\\
 (s_{123},s_{124},s_{125},s_{126},s_{134})&=(1800,1800,1800,1800,-1000),\\
 (s_{135},s_{136},s_{145},s_{146},s_{156})&=(-580,-340,-2260,-2020,-1000).
\end{align*}
We use $\log(-s-i0)=\log|s|-i\pi\,\theta(s)$ and continue the principal
scalar square roots from $P_A$. The sign of $\epsilon_{ijkl}$ follows
from the oriented momenta.
A real frame for $P_A$, with the upper sign for the first index in each pair, is
\begin{equation*}
 p_{1,2}=(-30,0,\mp18,\mp24),\qquad
 p_{3,4}=(15,5,\pm10,\pm10),\qquad
 p_{5,6}=(15,-5,\pm10,\mp10).
\end{equation*}
Rotating $p_3$ and $p_4$ about the $x$ axis by $\theta=2\arctan(t/128)$
defines $P(t)$, $0\leq t\leq1$. Only two entries of $\mathbf{s}$ vary along this path.
\begin{equation}
 s_{23}(t)=-900-840\cos\theta-120\sin\theta,\qquad
 s_{45}(t)=500-400\sin\theta .
 \label{eq:bench-path}
\end{equation}
Thus $P(0)=P_A$, and at $P_B=P(1)$ we have
\begin{equation}
 s_{23}=-\frac{5707788}{3277},\qquad s_{45}=\frac{1618020}{3277},\qquad
 \epsilon_{1234}=\frac{420220800}{3277}\,i .
 \label{eq:bench-end}
\end{equation}
The rotation preserves momentum conservation, the mass shells and
$\Delta_5=0$. Substitution of the rational half-angle parameter gives
Eqs.~\eqref{eq:phys-s2}--\eqref{eq:phys-gram} throughout the interval.
We checked by interval arithmetic on the pullback of the alphabet that
all 438 letters remain finite and nonzero.
\begin{table}[!ht]
\caption{Boundary data and checks through weight four. The rank refers to
Eq.~\eqref{eq:reg-bc} before sunrise normalization. For HB it follows from
corank one. For HP and DH we count only rays contributing independent rows.
Dashes denote unreported counts or comparisons.}
\label{tab:bench-summary}
\centering
\small
\renewcommand{\arraystretch}{1.22}
\begin{tabular*}{\textwidth}{@{\extracolsep{\fill}}lccc@{}}
\hline\hline
 & HB & HP & DH\\
\hline
Masters & 223 & 426 & 569\\
Coefficients, $0\leq w\leq 4$ & 1115 & 2130 & 2845\\
Rank over $\mathbb Q$ & 222 & 425 & 568\\
\textsc{AMFlow}~2.0 & full family & --- & ---\\
\hline
GPL checks $(i,w)$ & $(158,2)\, (160,3)\, (18,4)$ & $(1,1)\, (2,2)\, (19,4)$ & $(2,1)\, (51,2)\, (39,4)$\\
$\delta_{\rm GPL}$ & $1.068\times10^{-50}$ & $1.003\times10^{-50}$ & $1.174\times10^{-50}$\\
$\delta_{\rm grid}$ & $3.192\times10^{-65}$ & $3.198\times10^{-66}$ & $4.557\times10^{-65}$\\
$\delta^{(1)}_{33}$ & $4.806\times10^{-65}$ & $1.038\times10^{-75}$ & $9.501\times10^{-76}$\\
$\delta^{(1)}_{65}$ & $2.471\times10^{-76}$ & $2.561\times10^{-75}$ & $1.261\times10^{-75}$\\
\hline\hline
\end{tabular*}
\end{table}

\noindent\textit{Checks.}---For complex coefficients define
$d(a,b)=|a-b|/\max(1,|b|)$. In Table~\ref{tab:bench-summary},
$\delta_{\rm GPL}$ is the maximum of $d(b^{[65]},b^{[50]})$ over the three
listed $(i,w)$ pairs per family. We reevaluated these entries with
\texttt{NumPolyLog} at 65 digits. The 50-digit data use \texttt{GiNaC} and
\texttt{NumPolyLog} for HB and HP and \texttt{NumPolyLog} for DH.
For HP, higher-precision transport fixes the rounding of cutoff-sensitive
components.
Let $c_n$ denote a coefficient at $P_B$ obtained with $n$ nodes.
We take $\delta_{\rm grid}=\max_{i,w}d(c_{33},c_{65})$ over the entire
family and $\delta^{(1)}_n$ to be the largest absolute difference
from Eq.~\eqref{eq:bench-sunrise} for $i=1$ over all five weights.
Both grids use the same boundary data. Their agreement tests the
numerical evolution at fixed input. The smallest sunrise residuals are sensitive to roundoff.
\clearpage
\noindent\textit{Boundary coefficients.}---We use the normalization of
Eq.~\eqref{eq:measure} and the native order of the pure bases.
For family $F$ the entry at row $i$ and column $w+1$ of
$F$\path{/boundary_PA_numeric_50.m}
is $b_{w,F,i}=[\epsilon^w]J_{F,i}(P_A)$.
These files contain all 6090 coefficients at 50 digits.
No additional phase or factorial multiplies the entries.
\begin{table}[!ht]
\caption{Coefficients of $J_{F,i}(P_A)$ through weight four. For each master we give
the real part above the imaginary part. Weight-zero integers are exact.
At higher weights we round to 16 significant digits and display
components below $10^{-40}$ in absolute value as zero.}
\label{tab:bench-A}
\centering
\small
\renewcommand{\arraystretch}{1.18}
\setlength{\tabcolsep}{2pt}
\begin{tabular*}{\textwidth}{@{\extracolsep{\fill}}lcrrrrr@{}}
\hline\hline
$F,i$ & & $\epsilon^0$ & $\epsilon^1$ & $\epsilon^2$ & $\epsilon^3$ & $\epsilon^4$\\
\hline
HB\,1 & $\mathrm{Re}$ & $4$ & $-32.75475649777681$ & $127.5295228861886$ & $-363.4680236930319$ & $887.0734435980162$\\
 & $\mathrm{Im}$ & $0$ & $0$ & $0$ & $0$ & $0$\\[2pt]
HB\,18 & $\mathrm{Re}$ & $4$ & $-32.75475649777681$ & $96.61429409616978$ & $-27.21726070542898$ & $-908.0012813837347$\\
 & $\mathrm{Im}$ & $0$ & $0$ & $0$ & $0$ & $0$\\[2pt]
HB\,160 & $\mathrm{Re}$ & $0$ & $0$ & $137.9535341230517$ & $-1188.556736742885$ & $2840.001453567948$\\
 & $\mathrm{Im}$ & $0$ & $0$ & $0$ & $866.7876186754564$ & $-7467.922225052210$\\[2pt]
HB\,208 & $\mathrm{Re}$ & $1$ & $-18.56706487989314$ & $86.98038008658738$ & $-177.3168985772368$ & $232.7124283883195$\\
 & $\mathrm{Im}$ & $0$ & $6.283185307179586$ & $-41.20017237534134$ & $77.28266944570017$ & $38.65367190718086$\\[2pt]
HB\,223 & $\mathrm{Re}$ & $0$ & $0$ & $0$ & $0$ & $1.154173525604209$\\
 & $\mathrm{Im}$ & $0$ & $0$ & $0$ & $0$ & $1.893600083442096$\\
\hline
HP\,1 & $\mathrm{Re}$ & $4$ & $-49.71686478737753$ & $223.4342590596897$ & $-268.2236386707652$ & $-1664.041848750471$\\
 & $\mathrm{Im}$ & $0$ & $25.13274122871835$ & $-312.3802743510847$ & $1734.612471567598$ & $-5796.058466266354$\\[2pt]
HP\,19 & $\mathrm{Re}$ & $4$ & $-49.71686478737753$ & $242.9139565064123$ & $-454.4564130848774$ & $-1095.997160089079$\\
 & $\mathrm{Im}$ & $0$ & $25.13274122871835$ & $-325.4189845120532$ & $1982.739024519892$ & $-7748.751222714925$\\[2pt]
HP\,226 & $\mathrm{Re}$ & $0$ & $0$ & $0$ & $-35.48580063765147$ & $-510.4405537433775$\\
 & $\mathrm{Im}$ & $0$ & $0$ & $-50.55199286127563$ & $809.6822043709312$ & $-5629.575255323290$\\[2pt]
HP\,420 & $\mathrm{Re}$ & $0$ & $0$ & $0$ & $0$ & $0$\\
 & $\mathrm{Im}$ & $0$ & $0$ & $0$ & $0$ & $0$\\[2pt]
HP\,421 & $\mathrm{Re}$ & $0$ & $0$ & $0$ & $0$ & $-0.3238472937244709$\\
 & $\mathrm{Im}$ & $0$ & $0$ & $0$ & $-0.1861746779327163$ & $1.643909542736609$\\
\hline
DH\,1 & $\mathrm{Re}$ & $4$ & $-50.90422482832372$ & $317.3252769041732$ & $-1341.564802093745$ & $4429.631848444646$\\
 & $\mathrm{Im}$ & $0$ & $0$ & $0$ & $0$ & $0$\\[2pt]
DH\,39 & $\mathrm{Re}$ & $4$ & $-53.47689382134342$ & $291.5679338796475$ & $-689.9553237746693$ & $-792.5808462556574$\\
 & $\mathrm{Im}$ & $0$ & $25.13274122871835$ & $-356.3861328105814$ & $2402.779958110926$ & $-10446.62817079534$\\[2pt]
DH\,483 & $\mathrm{Re}$ & $0$ & $0.3564749039280625$ & $-2.812135525852471$ & $-53.26201895719016$ & $453.1063606090762$\\
 & $\mathrm{Im}$ & $0$ & $1.570796326794897$ & $-2.363733023344273$ & $-42.83870150741180$ & $64.71550160927847$\\[2pt]
DH\,486 & $\mathrm{Re}$ & $0$ & $0$ & $0$ & $0$ & $0$\\
 & $\mathrm{Im}$ & $0$ & $0$ & $0$ & $0$ & $-5.488938617990062$\\[2pt]
DH\,487 & $\mathrm{Re}$ & $0$ & $0$ & $0$ & $0$ & $-0.2225247780767242$\\
 & $\mathrm{Im}$ & $0$ & $0$ & $0$ & $0$ & $2.709134799913281$\\
\hline\hline
\end{tabular*}
\end{table}
The six-line integral of Eq.~\eqref{eq:example} provides an analytic
check of the sheet. At $P_A$, Eq.~\eqref{eq:uv} gives
$U=V=25/324$. With $z_\pm=\tfrac12\pm\sqrt{14}/9$ one finds
\begin{equation}
 \frac{b_{2,\mathrm{HB},160}}{32}
 =\operatorname{Li}_2(z_+)-\operatorname{Li}_2(z_-)
 -2\log\!\frac{18}{5}\log\!\frac{9-2\sqrt{14}}{5}.
 \label{eq:bench-dilog}
\end{equation}
The nine-propagator examples include HB 223 and the parity-even and
parity-odd HP masters 420 and 421, respectively. At both points HP 420
vanishes through weight four, while HP 421 starts at weight three.
In the DH sector
with $D_9$ pinched, masters 483 and 487 have four-dimensional cuts,
whereas the numerator of 486 is proportional to $\mu_{12}$
[Sec.~\ref{sm:UT}]. Despite vanishing on the four-dimensional cut, this numerator gives a
nonzero weight-four coefficient.
\clearpage
\noindent\textit{Transport.}---We evaluate Eq.~\eqref{eq:transport} along Eq.~\eqref{eq:bench-path}
with \textsc{CHESS}~\cite{Liu:2026cpf}, using the exact weight-zero vector and 50-digit data at
weights one through four. We use 78-digit working precision on two Chebyshev--Lobatto grids,
\begin{equation*}
 t_j=\tfrac12\bigl[1-\cos(j\pi/(n-1))\bigr],\qquad
 j=0,\ldots,n-1,\qquad n=33,65.
\end{equation*}
\begin{table}[!ht]
\caption{Coefficients of $J_{F,i}(P_B)$ on the 65-node grid. The ordering and
rounding conventions are those of Table~\ref{tab:bench-A}. The 33-node
grid gives the same entries at the precision shown.}
\label{tab:bench-B}
\centering
\small
\renewcommand{\arraystretch}{1.18}
\setlength{\tabcolsep}{2pt}
\begin{tabular*}{\textwidth}{@{\extracolsep{\fill}}lcrrrrr@{}}
\hline\hline
$F,i$ & & $\epsilon^0$ & $\epsilon^1$ & $\epsilon^2$ & $\epsilon^3$ & $\epsilon^4$\\
\hline
HB\,1 & $\mathrm{Re}$ & $4$ & $-32.51488224321266$ & $125.5724596438553$ & $-355.8790144064076$ & $865.5049257847921$\\
 & $\mathrm{Im}$ & $0$ & $0$ & $0$ & $0$ & $0$\\[2pt]
HB\,18 & $\mathrm{Re}$ & $4$ & $-32.51488224321266$ & $94.33133394549498$ & $-17.53501500273297$ & $-932.8679458825695$\\
 & $\mathrm{Im}$ & $0$ & $0$ & $0$ & $0$ & $0$\\[2pt]
HB\,160 & $\mathrm{Re}$ & $0$ & $0$ & $137.9689391258621$ & $-1188.655479498889$ & $2840.070937999143$\\
 & $\mathrm{Im}$ & $0$ & $0$ & $0$ & $866.8844111627716$ & $-7468.542644085929$\\[2pt]
HB\,208 & $\mathrm{Re}$ & $1$ & $-18.68499942987094$ & $87.42157444262588$ & $-177.7331302815573$ & $233.4872126903888$\\
 & $\mathrm{Im}$ & $0$ & $6.283185307179586$ & $-40.82672494584287$ & $75.24933827751306$ & $42.37342190484599$\\[2pt]
HB\,223 & $\mathrm{Re}$ & $0$ & $0$ & $0$ & $0$ & $1.057609989761168$\\
 & $\mathrm{Im}$ & $0$ & $0$ & $0$ & $0$ & $1.735131067962538$\\
\hline
HP\,1 & $\mathrm{Re}$ & $4$ & $-49.61624071011836$ & $222.1848462994430$ & $-262.6186425664928$ & $-1670.718722202093$\\
 & $\mathrm{Im}$ & $0$ & $25.13274122871835$ & $-311.7480346273013$ & $1726.762179669813$ & $-5752.521295816663$\\[2pt]
HP\,19 & $\mathrm{Re}$ & $4$ & $-49.61624071011836$ & $241.6957570365673$ & $-448.1146031586892$ & $-1113.451742202907$\\
 & $\mathrm{Im}$ & $0$ & $25.13274122871835$ & $-325.0497799569631$ & $1977.961272093281$ & $-7719.659524284432$\\[2pt]
HP\,226 & $\mathrm{Re}$ & $0$ & $0$ & $0$ & $-35.48580063765147$ & $-510.4405537433775$\\
 & $\mathrm{Im}$ & $0$ & $0$ & $-50.55199286127563$ & $809.6822043709312$ & $-5629.575255323290$\\[2pt]
HP\,420 & $\mathrm{Re}$ & $0$ & $0$ & $0$ & $0$ & $0$\\
 & $\mathrm{Im}$ & $0$ & $0$ & $0$ & $0$ & $0$\\[2pt]
HP\,421 & $\mathrm{Re}$ & $0$ & $0$ & $0$ & $0$ & $-0.3276218810088348$\\
 & $\mathrm{Im}$ & $0$ & $0$ & $0$ & $-0.1889894253736184$ & $1.651477224246828$\\
\hline
DH\,1 & $\mathrm{Re}$ & $4$ & $-50.79280463401443$ & $315.9088890562518$ & $-1332.745425071200$ & $4392.385419382109$\\
 & $\mathrm{Im}$ & $0$ & $0$ & $0$ & $0$ & $0$\\[2pt]
DH\,39 & $\mathrm{Re}$ & $4$ & $-53.47689382134342$ & $291.5679338796475$ & $-689.9553237746693$ & $-792.5808462556574$\\
 & $\mathrm{Im}$ & $0$ & $25.13274122871835$ & $-356.3861328105814$ & $2402.779958110926$ & $-10446.62817079534$\\[2pt]
DH\,483 & $\mathrm{Re}$ & $0$ & $0.3502640206661554$ & $-2.658756859203683$ & $-55.01072180793858$ & $461.9404251187632$\\
 & $\mathrm{Im}$ & $0$ & $1.570796326794897$ & $-2.229009593134472$ & $-43.59745422141635$ & $64.14482424934081$\\[2pt]
DH\,486 & $\mathrm{Re}$ & $0$ & $0$ & $0$ & $0$ & $0$\\
 & $\mathrm{Im}$ & $0$ & $0$ & $0$ & $0$ & $-5.332991495467418$\\[2pt]
DH\,487 & $\mathrm{Re}$ & $0$ & $0$ & $0$ & $0$ & $-0.2142518817072627$\\
 & $\mathrm{Im}$ & $0$ & $0$ & $0$ & $0$ & $2.683497857195669$\\
\hline\hline
\end{tabular*}
\end{table}
The sunrise depends on a single scale $s$, namely $s_{13}$, $s_{45}$ and $s_{135}$ for
HB, HP and DH, respectively. With $r_F=s(P_B)/s(P_A)$,
\begin{equation}
 (r_{\rm HB},r_{\rm HP},r_{\rm DH})=
 \left(\frac{15901}{16385},\frac{80901}{81925},\frac{468593}{475165}\right),\qquad
 J_{F,1}(P_B)=r_F^{-2\epsilon}J_{F,1}(P_A).
 \label{eq:bench-ratios}
\end{equation}
For each grid we compare the coefficients with the expansion
\begin{equation}
 [\epsilon^w]J_{F,1}(P_B)=
 \sum_{k=0}^w\frac{(-2\log r_F)^k}{k!}\,b_{w-k,F,1}.
 \label{eq:bench-sunrise}
\end{equation}
\end{document}